\documentclass[sigconf,nonacm]{acmart}

\usepackage{booktabs}
\usepackage{amsmath}

\AtBeginDocument{%
  }

\begin{document}

\title{Mixture-of-Quants: Hosting High-Precision LLMs at Low-Precision Memory Bandwidth}

\author{Junade Ali}
\email{jali@turing.ac.uk}
\affiliation{%
  \institution{The Alan Turing Institute}
  \city{London}
  \country{UK}
}

\author{Chris Hicks}
\email{c.hicks@turing.ac.uk}
\affiliation{%
  \institution{The Alan Turing Institute}
  \city{London}
  \country{UK}
}

\renewcommand{\shortauthors}{Ali and Hicks}

\begin{abstract}
Serving a Large Language Model (LLM) to a single user is bound by memory bandwidth: every generated token requires the entire weight set to be read from memory. Quantising weights to 4 bits halves the traffic of an 8-bit model but measurably degrades reasoning. We propose \emph{Mixture-of-Quants} (MoQ), which exploits the observation that at each decode step the difference between the 4-bit model's two highest token probabilities indicates whether the 8-bit weights would produce a different output. By default, MoQ decodes each new token at 4~bits. Only when the top-2 softmax margin falls below a threshold is the token recomputed from the 8-bit weights. The 8-bit weights are stored as the 4-bit plane plus a 4-bit residual, so the store is the same size as an 8-bit model but only 4 bits per weight are read on the majority of tokens. Across three 27B--31B parameter architectures and $\approx$300,000 scored positions, the margin predicts 4-bit/8-bit disagreement with AUROC of 0.93--0.95, catching 80\% of disagreements whilst escalating 12\%--16\% of positions. On 3,000 paired SuperGPQA questions with a 32,768-token reasoning budget, escalating 31\% of tokens lifts accuracy from 57.2\% (4-bit) to 58.9\%, matching the 8-bit model (58.9\%, exact McNemar $p = 1.000$) and beating 4-bit at the same significance as the 4-bit/8-bit gap itself ($p = 0.010$). By physically relocating weights between HBM3 (3,850 GB/s) and Grace LPDDR (84 GB/s) on GH200 superchips, we show MoQ's throughput advantage over 8-bit rises monotonically from 1.38$\times$ to 1.70$\times$ as bandwidth falls, and that placing the rarely-read residual plane in slow memory is 3.9$\times$ faster than spreading the same bytes uniformly, a trade a flat 8-bit model cannot make.
\end{abstract}




\maketitle

\section{Introduction}

Large Language Model (LLM) inference has become Web infrastructure. Chat interfaces, coding assistants, retrieval-augmented search and agentic systems that browse, call tools and reason for thousands of tokens are all served by the same operation: decoding one token at a time from a model whose weights occupy tens of gigabytes. For a single conversation, the regime of self-hosted, on-device and edge deployments, each token requires every weight to be read from memory whilst performing comparatively little arithmetic, so decode speed is limited by memory bandwidth\cite{pope2022efficiently,gholami2024ai,yuan2024llm}. It can be particularly true in agentic Web workloads where single agent step may generate a long chain of reasoning for one user, and the cost of every reasoning token is a full pass over the weights.

Weight quantisation is the standard response. Storing weights in 8 bits rather than 16 halves the traffic; 4 bits halves it again \cite{frantar2022gptq,lin2023awq,kurtic2024give}. However, the two halvings are not equal: 8-bit weights are widely reported to be indistinguishable from the 16-bit model, whilst 4-bit weights degrade multi-step reasoning in a manner that is small on average but concentrated in long reasoning chains \cite{li2025quantization,liu2025quantization,lian2026quantization}. Operators must therefore choose between the speed of 4 bits and the accuracy of 8 bits for every token they serve.

This choice is unnecessarily coarse. Quantisation error perturbs the output distribution, however whether that perturbation changes the token emitted depends on how close the decision was: where the 4-bit model is confident, no plausible perturbation reorders the top candidates; where they are nearly tied, a small one flips them. It is unknown as to whether a signal already computed during decoding, the gap between the top two softmax probabilities, predicts this event well enough to be worth acting on, and if so, whether acting on it recovers 8-bit accuracy at less than 8-bit cost.

In this paper we propose \emph{Mixture-of-Quants} (MoQ), a form of conditional computation in which the mixture is over quantisation planes: a model decodes at 4 bits and, at each position, the 4-bit top-2 margin decides whether that token is recomputed at 8 bits over the shared KV cache. The 8-bit weights are held as a nested store, a 4-bit base plane plus a 4-bit residual plane, exactly the size of an 8-bit checkpoint. The saving is in bytes read per token, which is the quantity that binds single-stream decoding.

We therefore seek to answer the following research questions in this paper:
\begin{itemize}
  \item \textbf{RQ1:} Can the uncertainty of a low-precision model predict when higher precision is needed, and at what escalation cost?
  \item \textbf{RQ2:} Does conditional precision escalation recover the accuracy of the high-precision model on a reasoning benchmark?
  \item \textbf{RQ3:} Under what memory-bandwidth conditions does conditional precision improve throughput over a flat high-precision model?
  \item \textbf{RQ4:} Can the two-plane store exploit tiered memory in a way a flat store cannot?
\end{itemize}

Our contributions are threefold. Firstly, we quantify on three architectures and $\approx$300,000 positions how well the top-2 margin of a 4-bit model predicts disagreement with its 8-bit counterpart. Secondly, we demonstrate on 3,000 paired SuperGPQA questions that gating 31\% of tokens recovers the full 8-bit accuracy gap. Finally, by relocating weights physically between HBM3 and LPDDR on GH200 superchips, we measure where the cascade overtakes flat 8-bit, where it does not, and how the two planes should be placed across tiered memory.

\section{Related Work}

\subsection{The Memory Wall in LLM Decoding}

LLM inference is now a Web-scale utility, and its cost is increasingly a memory cost. Arithmetic throughput has grown far faster than memory bandwidth, so the binding constraint on serving is moving from compute to the memory system \cite{gholami2024ai,ma2026challenges}. Single-stream decoding is the extreme case: it reads the entire weight set once per token and cannot overlap successive passes, so it is bounded by memory bandwidth \cite{pope2022efficiently,yuan2024llm}. The bandwidth that would relieve it, high-bandwidth memory (HBM), is the scarcest component of an accelerator, and precisely what self-hosted, edge and consumer deployments lack \cite{song2023powerinfer,xue2024powerinfer2}. Two developments sharpen the problem for the Web: agentic systems decode long chains of reasoning and tool calls for a single user, the regime in which weight traffic dominates \cite{lian2026quantization}; and serving models locally or on CPU-attached memory, for cost, latency and privacy, places them on memory an order of magnitude slower than HBM \cite{wei2026hbm,saxena2026boost}. With many concurrent streams the constraint moves back to compute \cite{atmer2025prefill,recasens2026slim}, however the single-stream regime is the one Web users and agents experience as latency.

A substantial systems literature reduces or hides weight traffic without changing its numerical representation. \emph{LLM in a flash} streams weights from flash for devices whose DRAM cannot hold the model \cite{alizadeh2023llm,xue2024powerinfer2,son2026exploring}; FlexGen trades latency for throughput through hierarchy-aware offload \cite{sheng2023flexgen}; contextual sparsity avoids touching most weights at all \cite{liu2023deja,song2023powerinfer}; and heterogeneous-memory serving attacks the ceiling at system level \cite{wei2026hbm,saxena2026boost}. Mixture-of-experts models \cite{shazeer2017outrageously,fedus2021switch,deepseekai2024deepseekv3} reduce compute per token but not stored parameters, so their serving literature concerns getting experts to the accelerator in time \cite{he2024expertflow,zhou2025floe}. Quantisation composes with all of these by reducing the bytes each must move.

\subsection{Quantisation and Its Cost}

Post-training quantisation established the one-shot template through second-order rounding \cite{frantar2022gptq}, activation-aware scaling \cite{lin2023awq}, outlier handling \cite{dettmers2022llmint8,xiao2022smoothquant} and rotation \cite{ashkboos2024quarot,gong2024survey}. Kernels such as MARLIN \cite{frantar2024marlin} and Machete \cite{wilkinson2024machete} make mixed-input weight-only inference efficient. On task accuracy the record is mixed. Kurtic et al. \cite{kurtic2024give} found 8-bit and several 4-bit schemes broadly competitive with 16-bit, however reasoning-specific studies find degradation concentrated in long chains \cite{li2025quantization,liu2025quantization}, with token inflation \cite{lian2026quantization} and silent failures \cite{oladri2026silent} as secondary effects.

\subsection{Multi-Precision Representations}

The representation we use has a lineage: any-precision and switchable-precision networks \cite{yu2019anyprecision,guerra2020switchable}, Any-Precision LLM's overlaid 3- to 8-bit models \cite{park2024anyprecision} and Matryoshka Quantization's nested integers \cite{nair2025matryoshka,kleinegger2026matgptq}. Residual refinement, a low-bit base plus quantised corrections, is now a family \cite{luo2026recurrent,chen2026bpdq,xie2025nestquant,chen2025r2q,babaoglu2026multibitwidth}, and NestedFP overlays FP8 inside FP16 switched on serving load \cite{lee2025nestedfp}. Closest to our store is DecDEC \cite{park2025decdec}, which holds a 4-bit residual in CPU memory and on every decode step fetches the rows for the channels whose activations are currently largest. Its selection is by channel, on every token; none of these decide per token whether to read the residual at all.

\subsection{Runtime Precision Selection and Cascades}

Precision that varies during inference is established: Progressive Mixed-Precision Decoding lowers precision from prefill through decode \cite{chen2024progressive} and MorphServe swaps quantised layers under load \cite{su2025morphserve}. Content-driven selection is the closer neighbourhood: FlexQuant adjusts bit widths per token from entropy \cite{liu2025flexquant}, MoBiQuant routes tokens by sensitivity \cite{wang2026mobiquant} and SPEAR gates per-token error compensators \cite{liu2026spear}. These allocate precision from a proxy for difficulty, but do not offer a measured prediction of cross-precision disagreement.

CascadeCNN \cite{kouris2018cascadecnn} is the direct precedent in precision: low- and high-precision units in cascade, with a confidence unit forwarding inputs the low-precision unit likely misclassified, applied per image to CNNs on FPGAs. In language models, Confident Adaptive Transformers predict consistency with a reference model \cite{schuster2021consistent,schuster2022confident}; selective prediction supplies the risk--coverage language \cite{geifman2017selective}; Gupta et al. analyse token-level deferral for cascades \cite{gupta2024language}; and Big Little Decoder invokes a large model only on a small model's low-confidence tokens \cite{kim2023speculative,zheng2025citer,narasimhan2024faster}.

\subsection{Speculative Decoding and Quantisation}

Speculative decoding drafts several tokens cheaply and verifies them in one pass of the target \cite{leviathan2022fast,chen2023accelerating,xia2024unlocking}, with self-drafting heads \cite{cai2024medusa}, feature-level drafters \cite{li2024eagle,li2025eagle3} and block-diffusion drafters such as DFlash \cite{chen2026dflash}. QSpec is the closest precision-switched system: it drafts under W4A4 and verifies under W4A16, reusing weights and KV cache \cite{zhao2024qspec}. Critically, its two stages share identical 4-bit weights and switch only activation precision, so verification moves no extra weight bytes; where escalation raises \emph{weight} precision, as here, every verification reads more bytes, which is why a predictive gate is worth building. Other work uses low-bit drafts or gated verification \cite{georganas2025mlspecqd,huang2026quasar,liu2026confspec}; Zhang et al. caution that tree-style speculation erodes the memory benefit of 4-bit targets \cite{zhang2025speculative}.

\subsection{Literature Gap}

Reading these literatures together, three gaps remain. Firstly, no prior work quantifies how well a signal already available during decoding predicts $\arg\max_{4} \neq \arg\max_{8}$ for one model's two precisions across architectures. Secondly, whilst multi-precision stores exist, none measures whether reading the high plane conditionally recovers high-precision end-task accuracy at a resolved sample size, nor where in the bandwidth regime it pays. Finally, DecDEC shows a residual can live in slow memory when a slice is read every token; what a residual read only on gated tokens does to the placement question has not been measured. This paper addresses all three.

\section{Design}

We seek to state determine under which circumstances a margin-gated cascade should recover 8-bit accuracy at less than 8-bit traffic, and when it should not.

\subsection{The Nested Store}

Let $W$ be a 16-bit weight matrix. The 4-bit \emph{base plane} $Q_4(W)$ is an ordinary round-to-nearest, group-wise symmetric 4-bit quantisation. Dequantising it leaves an error $W - \mathrm{deq}(Q_4(W))$, which we quantise again with the same scheme to form a 4-bit \emph{residual plane} $R_4$. The 8-bit reconstruction reads both planes:
\begin{equation}
  \hat{W}_8 = \mathrm{deq}(Q_4(W)) + \mathrm{deq}(R_4).
  \label{eq:nested}
\end{equation}
Eq.~(\ref{eq:nested}) is a store of 8 bits per weight, the size of a flat 8-bit checkpoint up to a second set of group scales ($\approx$1.5\%), however it can be read at 4 bits per weight when only the base is required. The residual removes 92.9\% of the base plane's reconstruction error (Section~5), against the 93.75\% a flat 8-bit grid with a 16$\times$ finer step would remove, so the two are near-equivalent constructions of 8 bits, and the base plane is byte-identical to the standalone 4-bit model.

\subsection{The Gate}

At each decode position the 4-bit model produces a distribution over the vocabulary. Let $p_1$ and $p_2$ be its two largest softmax probabilities. The \emph{top-2 margin} is
\begin{equation}
  m = p_1 - p_2, \qquad 0 \le m \le 1,
  \label{eq:margin}
\end{equation}
and the gate escalates whenever $m < \tau$ for a threshold $\tau$. The event the gate is trying to predict is \emph{divergence}, $D = [\arg\max_4 \neq \arg\max_8]$: the 4-bit model emitting a different token from the one the 8-bit model would have emitted under the same context. The margin should carry this signal because quantisation error enters as a perturbation of the logits, and a perturbation of fixed size can only reorder two candidates if the gap between them is smaller than the perturbation. The margin costs a top-2 over one logit vector, negligible against a forward pass, and any decode loop that samples a token already holds it; it is a ranking signal, and Section~\ref{sec:rq1} measures how well it ranks.

For a given $\tau$ the gate has an \emph{escalation rate} $f = \Pr[m < \tau]$ and a \emph{recall} $\Pr[m < \tau \mid D]$, the fraction of divergences caught. Sweeping $\tau$ traces a risk--coverage curve \cite{geifman2017selective}, and the divergence rate $\Pr[D]$ bounds what any gate can recover.

\subsection{Traffic and Break-Even}

The gate's decision is available only once the 4-bit forward has produced the margin, so an escalated token is computed twice: once at 4 bits, then again reading both planes. The first pass cannot be reused, because the activations entering each layer differ between the two precisions. A token that does not escalate therefore reads 4 bits per weight and one that does reads 12, giving an average weight traffic of
\begin{equation}
  b(f) = 4 + 8f
  \label{eq:traffic}
\end{equation}
bits per weight: 5.0 at $f = 0.13$ and 6.5 at $f = 0.31$, against a flat 8. The cascade reads fewer bytes than the 8-bit model whilst fewer than half of tokens escalate. This is a bandwidth claim and not a capacity claim; nothing is saved in memory footprint.

Bytes not read are only worth what a byte of bandwidth is worth. Let $t_4$ be the time of a 4-bit decode step, $t_8$ that of an 8-bit step and $c$ the cost of an escalation, which is at least a full 8-bit forward, $c \ge t_8$. The cascade's step time is
\begin{equation}
  t(f) = t_4 + f\,c,
  \label{eq:step}
\end{equation}
and it beats the flat 8-bit model whilst $t(f) < t_8$, i.e. for escalation rates below the break-even
\begin{equation}
  f^{\ast} = \frac{t_8 - t_4}{c} \le 1 - \frac{t_4}{t_8}.
  \label{eq:breakeven}
\end{equation}
Eq.~(\ref{eq:breakeven}) makes two predictions which Section~\ref{sec:rq3} tests. When bandwidth is abundant, $t_8 \approx t_4$ because neither step is bound by weight traffic, so $f^{\ast} \to 0$ and any escalation loses. When bandwidth is scarce, $t_8 \to 2 t_4$ and $f^{\ast} \to 1/2$: the cascade pays whilst fewer than half of tokens escalate. An implementation whose escalation carries overhead beyond $t_8$ sits below this limit.

\subsection{Plane Placement}

Eq.~(\ref{eq:traffic}) has a second consequence. The base plane is read on every token, and again on escalated ones, whereas the residual is read only on the fraction $f$ that escalate, so a byte of fast memory spent on the base is worth $(1+f)/f$ times a byte spent on the residual: if a fixed volume of weights must sit in slow memory, it should be the residual. A flat 8-bit model has no rarely-read plane and cannot make this trade. Section~\ref{sec:rq4} tests it.

\subsection{Varying Bandwidth Physically}

To measure the cascade across memory speeds without simulation we relocate a share $s$ of weight bytes from HBM3 (bandwidth $B_H$) into the CPU-attached LPDDR of a Grace--Hopper superchip (bandwidth $B_G$), which the GPU addresses directly. Reads are then served from both pools and the effective bandwidth is the harmonic mix
\begin{equation}
  B_{\mathrm{eff}}(s) = \left( \frac{1-s}{B_H} + \frac{s}{B_G} \right)^{-1}.
  \label{eq:mix}
\end{equation}
With the measured $B_H = 3{,}850$ GB/s and $B_G = 83.8$ GB/s, Eq.~(\ref{eq:mix}) gives 701 GB/s at $s = 0.1$, 266 GB/s at $s = 0.3$ and 164 GB/s at $s = 0.5$; a direct measurement of a 70/30 split read 299 GB/s against 286 predicted. These span the range from datacentre HBM to LPDDR-class memory of the kind found in laptops, phones and CPU-attached pools, measured here through GH200's C2C link.

\section{Data}

\textbf{Models.} We use three dense instruction-tuned architectures of comparable size: \emph{Muse Glimmer 30B} \cite{meta2026museglimmer} as the primary model on which every research question is evaluated, and \emph{Qwen3.8-27B} \cite{qwen2026qwen38} and \emph{Gemma4-31B-it} \cite{google2026gemma4} for RQ1, with Qwen also replicating the 4-bit/8-bit gap in RQ2. The three differ in attention design (Qwen3.8 uses Gated DeltaNet blocks; Gemma4 local/global attention). We additionally score \emph{Oblivion} \cite{ali2026oblivion}, a model that fuses a Muse Glimmer trunk with donor blocks from Qwen3.8 and Gemma4 and is served at 16 bits or with runtime FP8 weights; it has no 4-bit path in the same scheme, so it tests only whether the gate generalises to a 16-bit/8-bit pair.

\textbf{SuperGPQA} \cite{team2025supergpqa} is a multiple-choice graduate-level benchmark spanning 285 disciplines, used for accuracy (RQ2). We draw a fixed sample of 3,000 questions and answer each under every arm with identical prompts, greedy decoding, a 32,768-token output budget and a 65,536-token context, paired on identical questions. The 4-bit/8-bit difference is $\approx$1.7 points, which GPQA Diamond \cite{rein2023gpqa} at 198 items ($\pm 5$ points) cannot resolve and $n = 3{,}000$ can.

\textbf{GPQA Diamond} prompts are used only as a source of reasoning trajectories for the divergence (RQ1) and throughput (RQ3, RQ4) measurements: one fixed trajectory of 198 sequences per model, so that every arm scores or decodes identical token sequences; nothing is graded.

\section{Experimental Set-up}

\textbf{Hardware.} All experiments ran on the Isambard-AI supercomputer \cite{isambardai2025} on NVIDIA GH200 Grace Hopper superchips \cite{nvidia2024gh200}. Each superchip pairs a Hopper GPU with 96 GB of HBM3 (measured streaming read 3,850 GB/s) and a 72-core Grace CPU with LPDDR5X, which the GPU addresses directly over NVLink-C2C at a measured 83.8 GB/s. This 46$\times$ spread between two pools the same GPU can read allows bandwidth to be varied physically without simulation. Weight tensors are relocated after weight load and before CUDA graph capture by allocating mapped host memory and substituting the device pointer (verified bit-identical and to survive graph replay); selection by tensor name and byte fraction lets the two planes be placed independently in RQ4.

\textbf{Software.} Inference uses vLLM 0.28.2 \cite{kwon2023vllm} with a plugin implementing the nested store and the gate as a custom compiled operator, so the base forward stays fully CUDA-graphed. The escalated forward cannot be captured, because a captured graph replays whichever plane was live at capture, so it runs with graphs disabled (Section~\ref{sec:rq3}).

\textbf{Quantisation.} Throughout, \emph{4-bit} and \emph{8-bit} denote integer weight-only quantisation with 16-bit activations (W4A16 and W8A16), and \emph{16-bit} the unquantised BF16 checkpoint; where an 8-bit arm is instead the runtime FP8 path (Oblivion; Section~\ref{sec:dflash}) we say so. The 4-bit and 8-bit arms come from one recipe differing in exactly one field, the bit width: round-to-nearest, calibration-free, symmetric, group size 128, built with LLM Compressor \cite{llmcompressor2024} and served by the same Hopper mixed-input kernels \cite{wilkinson2024machete}, so a 4-versus-8 comparison is about bit width. The output head is 16-bit in every arm. The nested store's base plane is copied verbatim from the standalone 4-bit checkpoint and its residual built from the 16-bit source as in Eq.~(\ref{eq:nested}); dequantising each plane against the 16-bit source, the base alone has 11.5\% relative weight error and base plus residual 0.83\% (Muse) and 0.82\% (Qwen), a 14$\times$ reduction, so escalation reconstructs weights to under 1\% error.

\textbf{Divergence (RQ1).} One fixed trajectory per model is scored through both precisions, so divergence is a per-position comparison under identical context. Thresholds are derived from our own data at target recall levels.

\textbf{Accuracy (RQ2).} Answers are graded on the parsed final letter; significance is by exact McNemar test on discordant pairs \cite{mcnemar1947}. Questions whose reasoning exhausted the 32,768-token budget were scored incorrect; we report their rates and a robustness check excluding them.

\textbf{Throughput (RQ3, RQ4).} Single-stream decoding, CUDA graphs on, single tenant, 256 generated tokens over the fixed trajectory, 3 independent runs per cell (6 at 30\% Grace residency). Both conditions are load-bearing: under eager execution 4-bit and 8-bit decode become indistinguishable (69.30 versus 69.40 ms per step), and co-tenant arms contend for the single C2C link (42.96 tok/s with four arms in parallel against 18.00 alone).

\textbf{Statistical floor.} The nested store's base plane is byte-identical to the standalone 4-bit checkpoint, yet across 1,200 questions at temperature 0 the two disagree on 93 (48/45, $p = 0.84$) owing to reduction-order nondeterminism in the engine; we treat $\approx$45--60 discordant pairs as a floor. From an initial 1,200 questions (gap 1.83 points, $p = 0.092$) we predicted $n \approx 3{,}000$ for 80\% power.

\section{RQ1: Can Low-Precision Uncertainty Predict When Higher Precision Is Needed?}
\label{sec:rq1}

We seek to establish whether the 4-bit model's top-2 margin, Eq.~(\ref{eq:margin}), predicts the positions at which it disagrees with the 8-bit model, and what escalation rate a given recall costs.

\begin{figure*}[t]
  \centering
  \includegraphics[width=\textwidth]{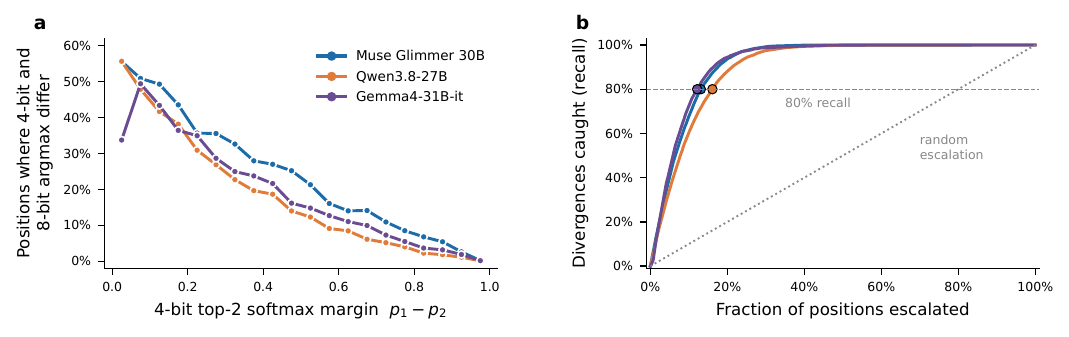}
  \caption{Divergence Rate by 4-bit Margin (a) and the Escalation--Recall Curve (b) for Three Architectures. Gemma's lowest bin is depressed by 726 exact top-2 ties (0.7\% of positions) which both precisions break identically by token index; excluding them it diverges at 61.6\%.}
  \Description{Two panels. Left: probability that the 4-bit and 8-bit argmax differ, plotted against the 4-bit top-2 margin in twenty bins, falling from about 50 percent at the lowest margins to zero at margins near one, for Muse Glimmer 30B, Qwen3.8-27B and Gemma4-31B-it. Right: fraction of divergences caught against fraction of positions escalated, with all three curves rising steeply above the diagonal and the 80 percent recall points marked between 12 and 16 percent escalation.}
  \label{fig:q1}
\end{figure*}

\begin{table}[t]
  \caption{Margin as a predictor of 4-bit/8-bit divergence.}
  \label{tab:q1}
  \small
  \begin{tabular}{@{}lrrrrr@{}}
    \toprule
    Model & Positions & Diverge & AUROC & $\tau_{80}$ & Escalate$_{80}$ \\
    \midrule
    Muse Glimmer 30B & 101,376 & 6.24\% & 0.946 & 0.544 & 13.1\% \\
    Qwen3.8-27B & 100,681 & 7.42\% & 0.934 & 0.405 & 16.1\% \\
    Gemma4-31B-it & 99,225 & 4.67\% & 0.944 & 0.536 & 12.2\% \\
    \midrule
    Oblivion (16-bit/8-bit) & 101,376 & 1.97\% & 0.975 & 0.246 & 5.5\% \\
    \bottomrule
  \end{tabular}
  \par\smallskip\footnotesize 198 GPQA Diamond trajectories per model, teacher-forced. $\tau_{80}$ is the threshold at which 80\% of divergences are caught; Escalate$_{80}$ is the share of positions escalated at that threshold. Oblivion is scored 16-bit against runtime FP8.
\end{table}

The divergence rate itself is the first result. 4-bit and 8-bit decoding of the same model, under identical context, emit different tokens at 6.24\% of positions on Muse, 7.42\% on Qwen and 4.67\% on Gemma, as shown in Table~\ref{tab:q1}. This is the quantity any gate is trying to recover: caught perfectly, the cascade would read 4 bits per weight on 93\%--95\% of tokens.

The margin ranks these positions well. Figure~\ref{fig:q1}(a) shows divergence probability falling steeply with the margin: positions in the lowest margin decile diverge 42.3\% (Muse), 44.9\% (Qwen) and 34.0\% (Gemma) of the time; positions with margin above 0.9, 0.15\%--0.24\%. The area under the receiver operating characteristic is 0.946, 0.934 and 0.944 respectively. Figure~\ref{fig:q1}(b) shows the resulting risk--coverage curve: catching 80\% of divergences costs 13.1\%, 16.1\% and 12.2\% of positions; catching 90\% costs 17.5\%, 21.2\% and 16.3\%. The three curves lie almost on top of one another, so the shape of the trade-off is a property of round-to-nearest quantisation at this scale. Bootstrapping over the 198 trajectories, since positions within one are correlated, gives 95\% intervals within $\pm 0.004$ on AUROC and $\pm 0.8$ points on escalation at 80\% recall.

Two observations bound the claim. Firstly, the margin is not uniquely predictive: the top-1 probability alone gives AUROC of 0.947, 0.930 and 0.944, so the case for the margin is cost. Secondly, thresholds at matched recall differ across architectures (0.544 on Muse against 0.405 on Qwen), so a threshold must be derived per architecture, however the resulting escalation rates differ by only 3 points: the margin distribution shifts; the curve does not.

Finally, the mechanism generalises to the 16-bit/8-bit pair. On Oblivion, scored at 16 bits against runtime FP8, divergence is 1.97\% and 80\% recall costs 5.5\% of positions with AUROC 0.975. That is three times smaller than the 4-bit/8-bit divergence on the same trunk, so almost all of the precision damage lies in the 4-bit step, justifying escalation to 8 bits.

In relation to RQ1, the 4-bit top-2 margin predicts disagreement with the 8-bit model with AUROC of 0.93--0.95 across three architectures; 80\% of disagreements are caught by escalating 12\%--16\% of positions.

\section{RQ2: Does Conditional Precision Recover High-Precision Quality?}
\label{sec:rq2}

We seek to establish whether escalating the tokens the gate selects recovers 8-bit end-task accuracy, on a benchmark large enough to resolve the 4-bit/8-bit gap.

\begin{figure}[t]
  \centering
  \includegraphics[width=\columnwidth]{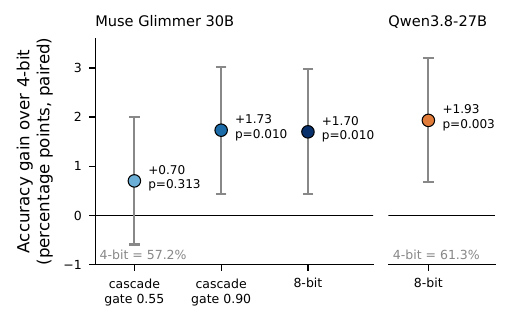}
  \caption{Paired SuperGPQA Accuracy Gain over 4-bit w/ 95\% CI}
  \Description{Dot plot of paired accuracy gain over the 4-bit model in percentage points with 95 percent confidence intervals from discordant pairs. Muse Glimmer 30B: cascade at gate 0.55 plus 0.70 points, p 0.313; cascade at gate 0.90 plus 1.73 points, p 0.010; 8-bit plus 1.70 points, p 0.010. Qwen3.8-27B: 8-bit plus 1.93 points, p 0.003.}
  \label{fig:q2}
\end{figure}

\begin{table}[t]
  \caption{SuperGPQA accuracy and paired comparisons.}
  \label{tab:q2}
  \small
  \begin{tabular}{@{}llrr@{}}
    \toprule
    Model & Arm & Accuracy & Live gate rate \\
    \midrule
    Muse Glimmer 30B & 4-bit & 57.20\% & -- \\
     & Cascade, $\tau = 0.55$ & 57.90\% & 17.5\% \\
     & Cascade, $\tau = 0.90$ & \textbf{58.93\%} & 30.7\% \\
     & 8-bit & 58.90\% & -- \\
    \midrule
    Qwen3.8-27B & 4-bit & 61.30\% & -- \\
     & 8-bit & \textbf{63.23\%} & -- \\
    \midrule
    \multicolumn{2}{@{}l}{Comparison (Muse unless stated)} & Diff. & Discordant / $p$ \\
    \midrule
    \multicolumn{2}{@{}l}{4-bit vs 8-bit} & $-1.70$ pt & 164/215, $p=0.010$ \\
    \multicolumn{2}{@{}l}{4-bit vs cascade $\tau=0.90$} & $-1.73$ pt & 171/223, $p=0.010$ \\
    \multicolumn{2}{@{}l}{Cascade $\tau=0.90$ vs 8-bit} & $+0.03$ pt & 142/141, $p=1.000$ \\
    \multicolumn{2}{@{}l}{Cascade $\tau=0.55$ vs $\tau=0.90$} & $-1.03$ pt & 120/151, $p=0.068$ \\
    \multicolumn{2}{@{}l}{Qwen 4-bit vs 8-bit} & $-1.93$ pt & 158/216, $p=0.003$ \\
    \bottomrule
  \end{tabular}
  \par\smallskip\footnotesize N=3,000 paired questions per arm; 32,768 output tokens, 65,536 context, greedy. Exact McNemar $p$ on discordant pairs. Live gate rate is the share of decoded tokens escalated, measured over 6.2M ($\tau=0.55$) and 10.4M ($\tau=0.90$) decode steps.
\end{table}

On 3,000 paired questions the 4-bit Muse model scores 57.20\% and the 8-bit model 58.90\%, a difference of 1.70 points with 164 questions won by 4-bit alone and 215 by 8-bit alone (exact McNemar $p = 0.010$). It replicates on Qwen3.8-27B: 61.30\% against 63.23\%, 1.93 points, $p = 0.003$ (Table~\ref{tab:q2}), so it is a property of the quantisation step.

The cascade recovers all of it. With $\tau = 0.90$, which escalated 30.7\% of the 10.4 million decoded tokens, the cascade scores 58.93\%, beating 4-bit by 1.73 points at the same significance as the 4-bit/8-bit gap itself ($p = 0.010$) and indistinguishable from 8-bit: 142 questions won by the cascade alone against 141 by 8-bit alone, $p = 1.000$ (Figure~\ref{fig:q2}). The discordance is as balanced as a paired comparison can be, and lies inside the nondeterminism floor.

The threshold must be tuned against the downstream metric. At $\tau = 0.55$, the threshold derived in Section~\ref{sec:rq1} for 80\% teacher-forced recall, the cascade escalated 17.5\% of live tokens and scored 57.90\%: above 4-bit and below 8-bit, but separable from neither ($p = 0.31$ against 4-bit). Raising the threshold to 0.90 adds 1.03 points ($p = 0.068$). That threshold was fixed on the first 1,200 questions and then applied to all 3,000; on the 1,800 questions never used to choose it, the cascade scores 59.94\% against 59.89\% for 8-bit (80/79, $p = 1.000$) and 1.67 points above 4-bit (135/105, $p = 0.061$, the same power as the selection-free 4-bit/8-bit gap on those questions, $p = 0.061$), so the effect is not an artefact of selecting $\tau$ on the evaluation data. Teacher-forced recall and end-task accuracy select operating points nearly twice as far apart in spend; a study reporting only the recall-derived threshold would have concluded, wrongly, that the cascade confers no accuracy benefit. The live escalation rate on SuperGPQA (17.5\% at $\tau = 0.55$) exceeds the 13.1\% predicted from teacher-forced positions and the 6.8\% on the short throughput trajectories: a gate rate must be quoted with its workload.

Budget exhaustion was balanced across arms and does not carry the result: 62 (4-bit), 52 (8-bit), 58 ($\tau=0.55$) and 54 ($\tau=0.90$) of 3,000 Muse questions, and 140 and 133 Qwen questions, hit the cap and were scored incorrect. Restricting to questions both arms answered leaves every conclusion unchanged: 4-bit versus 8-bit $-1.65$ points ($p = 0.011$), cascade versus 8-bit $-0.07$ ($p = 0.95$) and Qwen $-1.71$ ($p = 0.009$).

In relation to RQ2, escalating the least-confident 31\% of tokens recovers the entire 4-bit to 8-bit accuracy gap on SuperGPQA, whilst reading 4 bits per weight on the remaining 69\%.

\section{RQ3: When Does Conditional Precision Improve Throughput?}
\label{sec:rq3}

We seek to establish where in the memory-bandwidth regime the cascade is faster than a flat 8-bit model, and at what escalation rate it stops paying.

\begin{figure}[t]
  \centering
  \includegraphics[width=\columnwidth]{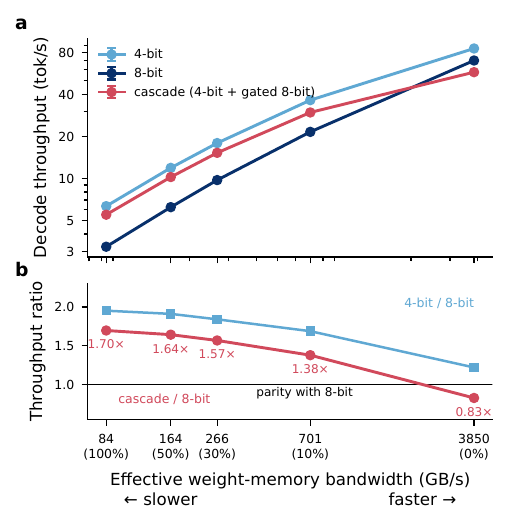}
  \caption{Decode Throughput (a) and Ratio to 8-bit (b) vs Effective Weight Bandwidth. N=3 runs per point (N=6 at 30\%), error bars s.d.; single-stream, CUDA graphs on, $\tau=0.55$.}
  \Description{Top: log-log plot of tokens per second against effective bandwidth for 4-bit, 8-bit and cascade arms; the cascade line lies between 4-bit and 8-bit at low bandwidth and below 8-bit at 3850 gigabytes per second. Bottom: ratio of cascade to 8-bit rising from 0.83 at full HBM to 1.38, 1.57, 1.64 and 1.70 as bandwidth falls, with the 4-bit to 8-bit ratio rising from 1.22 to 1.95.}
  \label{fig:q3}
\end{figure}

The cascade overtakes 8-bit as soon as memory is slow, and its advantage grows the slower memory becomes. Figure~\ref{fig:q3} shows throughput at five bandwidth points. With every weight in HBM the cascade decodes at 57.7 tok/s against 69.9 for 8-bit (0.83$\times$). With 10\% of weight bytes in Grace LPDDR it is 1.38$\times$ faster (29.7 against 21.6 tok/s); at 30\%, 1.57$\times$ (15.3 against 9.74); at 50\%, 1.64$\times$; and with every weight in LPDDR, 1.70$\times$ (5.51 against 3.25). Every separation between arms exceeds 10 standard deviations, and the ratio rises monotonically with slow-memory residency, as Eq.~(\ref{eq:breakeven}) predicts, with only the physical location of the bytes varied.

The 4-bit/8-bit ratio explains why. At full HBM, 4-bit is only 1.22$\times$ faster than 8-bit despite reading half the bytes, because decode there is launch-bound; at 100\% LPDDR residency the ratio is 1.95$\times$, the byte ratio. The cascade inherits this: where reading fewer bytes buys little, a second forward on 6.8\% of tokens is pure overhead, and where it buys nearly everything, the cascade holds 85\%--87\% of 4-bit throughput. The crossover lies between 3,850 and 701 GB/s effective bandwidth, and 701 GB/s is well above any LPDDR- or DDR-class device, so every such device sits on the winning side.

\begin{figure}[t]
  \centering
  \includegraphics[width=\columnwidth]{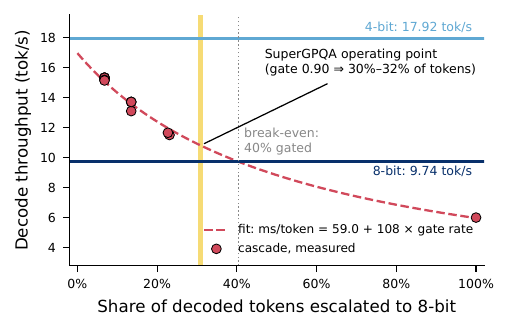}
  \caption{Cascade Throughput vs Escalation Rate at 30\% Grace Residency}
  \Description{Scatter of measured cascade throughput against the share of tokens escalated at 30 percent Grace residency, with a fitted curve, horizontal lines for the 4-bit and 8-bit throughputs, a vertical dotted line at the 40 percent break-even, and a shaded band marking the 30 to 32 percent operating point that matched 8-bit accuracy on SuperGPQA.}
  \label{fig:gate}
\end{figure}

The escalation rate has a measurable price and a break-even. Sweeping the threshold at 30\% residency, throughput falls from 15.3 tok/s at 6.8\% escalation to 13.7 at 13.5\%, 11.5 at 23.1\% and 6.01 at 100\%. Fitting Eq.~(\ref{eq:step}) gives $t_4 = 59.0$ ms and $c = 108$ ms, so with $t_8 = 102.7$ ms Eq.~(\ref{eq:breakeven}) puts break-even at $f^{\ast} = 40\%$ (Figure~\ref{fig:gate}). The 31\% operating point of Section~\ref{sec:rq2} lies inside this budget: the fit, whose measured points at 6.8\%--100\% bracket it from both sides, gives 10.8 tok/s at 30.7\% escalation, 1.11$\times$ the 8-bit model, and a direct measurement at $\tau = 0.90$ on the short trajectory, where that threshold escalates 13.5\% of tokens, gave 13.51 $\pm$ 0.35 tok/s, 1.39$\times$. Because the escalation rate depends on the workload as well as the threshold, throughput at the accuracy-matching threshold is a bracket where both ends clear parity. Eq.~(\ref{eq:traffic}) puts the traffic at 30.7\% escalation at 6.5 bits per weight, 19\% below a flat 8 and an ideal 1.24$\times$, against the 1.11$\times$ measured.

The fitted escalation cost of 108 ms is 1.06$\times$ the 8-bit step (102.7 ms): an escalation is, as Section~3.3 requires, a full second forward reading both planes, and only 6\% of it is the overhead of running that forward without CUDA graphs. With $c = t_8$, Eq.~(\ref{eq:breakeven}) gives $f^{\ast} = 1 - t_4/t_8 = 46\%$ at this bandwidth against the 40\% measured, the remainder being the gate's fixed cost (the fit's 59.0 ms intercept against a 55.8 ms 4-bit step). The same two-pass model, with no fitted parameters, reproduces the cascade's step time at every bandwidth-bound point in Figure~\ref{fig:q3} (178.8 ms predicted against 181.6 ms measured with all weights in LPDDR).

In relation to RQ3, conditional precision improves throughput over flat 8-bit wherever decode is bandwidth-bound, by 1.38$\times$--1.70$\times$ at 6.8\% escalation and 1.11$\times$--1.39$\times$ at the accuracy-matching rate, and not when weights sit entirely in HBM.

\section{RQ4: Exploiting Tiered Memory}
\label{sec:rq4}

We seek to establish whether the two-plane store allows fast memory to be spent where it is worth most, by holding the volume of slow-memory bytes fixed and varying only which plane is demoted.

\begin{figure}[t]
  \centering
  \includegraphics[width=\columnwidth]{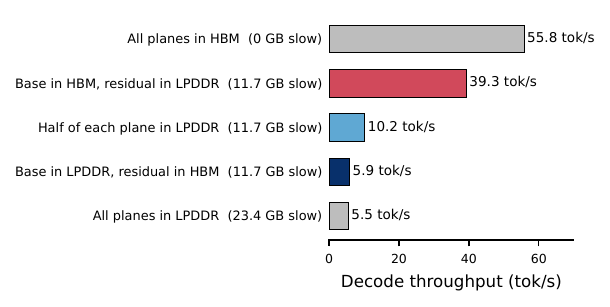}
  \caption{Throughput by Plane Placement at a Fixed Slow-Memory Budget}
  \Description{Horizontal bars of decode throughput for five placements: all planes in HBM 55.8 tokens per second; base in HBM and residual in Grace 39.3; half of each plane in Grace 10.2; base in Grace and residual in HBM 5.9; all planes in Grace 5.5.}
  \label{fig:q4}
\end{figure}

The residual belongs in slow memory. Figure~\ref{fig:q4} shows five placements of the 23.4 GB nested store on Muse at $\tau = 0.55$. With everything in HBM the cascade decodes at 55.8 tok/s; with everything in LPDDR, 5.5 tok/s. Placing the same 11.7 GB in LPDDR three ways gives three very different results: demoting the residual alone gives 39.3 tok/s, 70\% of the all-HBM throughput with half the store in slow memory; demoting half of each plane, 10.2 tok/s; and demoting the base alone, 5.85 tok/s, barely above the all-LPDDR bound.

The magnitudes follow from Section~3.4. Demoting the residual is 3.85$\times$ faster than spreading the same bytes uniformly and 6.71$\times$ faster than demoting the base, because the base is read on every token and the residual on 6.8\% of them; the 6.71$\times$ sits below the $(1+f)/f \approx 16\times$ of pure traffic accounting because both arms carry per-step costs that do not scale with slow traffic.

A flat 8-bit model cannot reproduce this at any budget: it has no rarely-read plane to demote, so every byte it places in slow memory is read on every token.

In relation to RQ4, the two-plane store exploits tiered memory by design: the 11.7 GB residual plane can live in memory 46$\times$ slower than HBM at a cost of 30\% of throughput, freeing half the fast memory.

\section{Interaction with Speculative Decoding}
\label{sec:dflash}

Speculative decoding is the other technique by which bandwidth-bound decoding is accelerated. We seek to establish that it preserves the ordering of precisions the gate exploits, and how the gate should sit inside a verify loop, where the drafter's disagreements are a second candidate signal.

\begin{figure*}[t]
  \centering
  \includegraphics[width=\textwidth]{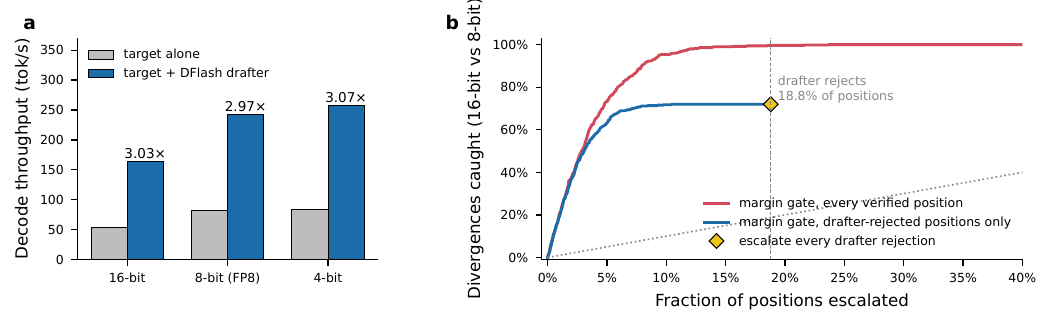}
  \caption{DFlash Speed-up by Target Precision (a) and Escalation Policies Under Speculation (b)}
  \Description{Left: grouped bars of decode throughput for 16-bit, 8-bit and 4-bit targets alone and with the DFlash drafter, showing 3.03, 2.97 and 3.07 times speed-ups. Right: divergences caught against fraction of positions escalated for three policies: the margin gate applied to every verified position, which reaches 99.6 percent recall at 18.8 percent escalation; the margin gate restricted to drafter-rejected positions, which plateaus at 72 percent; and escalating every drafter rejection, a single point at 18.8 percent escalation and 72 percent recall.}
  \label{fig:spec}
\end{figure*}

Speculation is precision-neutral. We measured DFlash \cite{chen2026dflash}, a block-diffusion drafter conditioned on the target's hidden states, over the standalone Muse arms at full HBM. Figure~\ref{fig:spec}(a) shows throughput rising from 54.2 to 164.4 tok/s at 16 bits (3.03$\times$), 81.9 to 243.1 at 8 bits (runtime FP8; 2.97$\times$) and 83.9 to 258.0 at 4 bits (3.07$\times$). The multiplier is the same at every precision, so the case for reading fewer bits survives speculation.

Under speculation there are three ways to decide which positions to escalate. Verification already computes the target's distribution at every drafted position, so the \emph{margin gate} of Section~\ref{sec:rq1} applies unchanged. Alternatively the drafter's rejections could serve as the gate, since a position at which a well-trained drafter disagreed with the target is plausibly one at which the target was uncertain. Finally the two may be combined, escalating only where the drafter was rejected \emph{and} the margin is low. We measured all three on the Muse trunk with the DFlash drafter over 26,914 verified positions, scoring 16-bit/8-bit (runtime FP8) divergence. The drafter rejected 18.8\% of positions; divergence was 7.00\% amongst rejected positions against 0.63\% amongst accepted, an 11$\times$ enrichment, and within the rejected set the margin retained AUROC of 0.90.

Enrichment does not make the drafter a good gate. Figure~\ref{fig:spec}(b) shows the three policies on the same axes. Escalating every rejection costs 18.8\% of positions and catches 72.0\% of divergences, because 28\% of the positions at which the precisions disagree were ones the drafter got right; the margin gate on every verified position catches 99.6\% at the same cost, and 80\% at 5.9\%. The conjunction inherits the drafter's ceiling, reaching 72.0\% at 10.4\% escalation and escalating slightly more than the margin alone below it. The drafter's disagreement therefore adds nothing to the margin as a predictor: the gate should read every verified position, and a drafter changes the cost model but not the signal.

What the drafter does change is the unit of escalation: an escalation recomputes the block (instead of tokens individually), so it amortises across several accepted tokens and a per-token threshold describes a different population. Executing the block-level correction inside a graph-captured target requires a scratch forward the captured graph supports, which this implementation does not yet provide, so end-to-end throughput of the gated speculative loop is left to future work.

\section{Analysis \& Limitations}

In relation to RQ1, the strongest result in this paper is the shape of the risk--coverage curve, nearly identical on three architectures and a fourth precision pair: a loop that already holds the top-2 probabilities can catch 80\% of 4-bit/8-bit disagreements by escalating one position in seven. The margin is a ranking signal; the top-1 probability ranks equally well, and the claim is that a confidence signal already in hand suffices.

In relation to RQ2, the result is a null on a paired test at $n = 3{,}000$ with balanced discordance (142/141), which we interpret as recovery of the 8-bit accuracy gap. A failure to reject is not itself equivalence, so we also read it as a non-inferiority test with the 1.70-point 4-bit deficit as the natural margin: the one-sided 95\% lower bound on the cascade's paired difference from 8-bit is $-0.89$ points, so it is non-inferior at any margin above 0.9 points, whilst the 4-bit deficit is significant at $p = 0.010$ on the same questions. The cascade's accuracy is established on one architecture; Qwen replicates the gap it would close ($p = 0.003$) and its cascade arm is left to future work.

In relation to RQ3, the throughput result is a bandwidth result: single-stream, single tenant, one accelerator, and it does not hold when every weight sits in HBM. In a saturated datacentre the constraint can move to compute \cite{recasens2026slim}. At 32k contexts KV-cache traffic grows equally for all arms and compresses every ratio towards parity without reordering them. The 40\% break-even sits near the 46\% of Eq.~(\ref{eq:breakeven}) and the 50\% limit of pure traffic accounting, so it is a property of the two-pass structure.

In relation to RQ4, placement was measured at one escalation rate on one model; its direction follows from which plane every token reads.

Two limitations are common to the whole study. Firstly, both arms are calibration-free round-to-nearest quantisations, so that bit width is their only difference; a calibrated 4-bit baseline would lower the divergence rate and the escalation budget, making the gate cheaper. Secondly, divergence counts argmax flips without weighting them by consequence \cite{kaplan2026calibrated}; Section~\ref{sec:rq2} shows the flips caught matter.

\section{Conclusion}

In this paper we have provided a method for hosting an LLM at 8-bit accuracy whilst reading 4 bits per weight on the majority of tokens: a 4-bit base plane plus a 4-bit residual stored as one 8-bit checkpoint, with the 4-bit model's own top-2 margin deciding per token whether to read the residual.

With regards to RQ1, the margin predicts 4-bit/8-bit disagreement with AUROC of 0.93--0.95 on three architectures, catching 80\% of disagreements at 12\%--16\% escalation. Turning to RQ2, escalating 31\% of tokens recovers the full 1.7-point 8-bit gap on 3,000 paired SuperGPQA questions. In relation to RQ3, the cascade's advantage over flat 8-bit rises from 1.38$\times$ to 1.70$\times$ as bandwidth falls, with break-even at 40\% escalation, and loses when bandwidth is free. Finally, in relation to RQ4, the residual plane can live in memory 46$\times$ slower than HBM at 3.85$\times$ the efficiency of uniform placement.

For practitioners on bandwidth-constrained or tiered memory the recommendation is direct: where a performant 4-bit kernel is available, store the 8-bit model as 4 + 4, keep the base plane in the fastest memory, demote the residual, and tune the gate threshold against the downstream metric. Future work may wish to lower the divergence rate with calibrated baselines, fold the gate into a speculative verify loop, close the Qwen cascade arm and extend the mechanism to mixture-of-experts models.

\section*{Ethical Considerations}
No human participants or personal data were involved; all models and benchmarks are publicly released under permissive licences.

\begin{acks}
This research was funded by NCSC, part of GCHQ. Model inference was performed on the Isambard-AI supercomputer, provided by UKRI.
\end{acks}

\bibliographystyle{ACM-Reference-Format}
\bibliography{references}

\appendix

\section{Reproducibility Details}

\textbf{Store construction.} The nested store is built from the standalone 4-bit checkpoint (base, copied byte-for-byte) and the 16-bit source. The residual $R_4$ is the group-128 symmetric 4-bit quantisation of $W - \mathrm{deq}(Q_4(W))$, packed 8 values per 32-bit word. Coverage was checked explicitly (416 base planes, 416 residual planes, none missing), since a store with missing shards produces uniform logits and empty output. Numerical validation dequantises each plane and compares against the 16-bit source per linear layer; every layer reports a 92.8\%--92.9\% reduction in relative error from base to base plus residual.

\textbf{Cascade validation.} Before any measurement, four checks were run on identical prompts: the cascade with the gate never firing reproduced the standalone 4-bit output (6/6); escalation changed the output relative to the base (6/6); gate rates at thresholds 0 and 1.01 were 0.0\% and 100\%; and 861 escalated forwards were logged at a mean of 86 ms. Token identity with the standalone 8-bit checkpoint is not expected and not claimed: the residual is a 4-bit quantisation of the base's error (without loading an independently quantised 8-bit model), so the two are different constructions of 8 bits, and escalation quality is characterised by divergence and end-task accuracy rather.

\textbf{Gate implementation.} The gate reads a per-forward context variable through a custom operator registered with the compiler so that the model remains compiled and the base forward remains graph-captured. The escalated forward runs with graph capture disabled. Escalation recomputes only the current position over the shared KV cache; an earlier implementation snapshotted and restored the cache at 17.7 ms per escalation, which was an implementation artefact and is disabled.

\textbf{Bandwidth variation.} Mapped host memory is allocated with \texttt{cudaHostAlloc(cudaHostAllocMapped)} and the device pointer obtained with \texttt{cudaHostGetDevicePointer}; the tensor is copied in and wrapped with a deleter that frees the host allocation. The hook runs after weight load and before graph capture, so the caching allocator is untouched and capture succeeds. Measured streaming-read bandwidths on the node were 3,850 GB/s (HBM3), 83.8 GB/s (mapped host memory), 83.9 GB/s (managed memory, CPU-preferred) and 55.4 GB/s (system malloc via address translation services). Two alternatives were rejected: extended GPU memory through host-NUMA virtual memory management, which the device reports as unsupported and which faulted under the primary context; and replacing the PyTorch allocator, which is illegal during graph capture.

\textbf{Gate rates by workload.} At $\tau = 0.55$ the gate escalated 6.8\% of tokens on the 198-sequence throughput trajectory (251 decode steps per run), 13.1\% of teacher-forced GPQA positions and 17.5\% of live SuperGPQA decode steps (6.2M steps). At $\tau = 0.90$ it escalated 13.5\% on the throughput trajectory, 23.7\% of teacher-forced positions and 30.7\% of live SuperGPQA steps (31.6\% on the first 1,200 questions, 30.2\% on the remaining 1,800; 10.4M steps). Escalation rates are always read from run logs.

\textbf{Threshold derivation.} The deployed threshold $\tau = 0.5536$ was derived at 80\% teacher-forced recall from an initial scoring pass of the Muse trajectory; the re-scoring reported in Table~\ref{tab:q1}, produced by the shipped data package, gives 0.544 at the same recall. The difference is the engine's nondeterminism floor and does not affect any conclusion.

\end{document}